\documentclass[fleqn,usenatbib,useAMS]{mnras}

\usepackage{graphicx}	
\graphicspath{{Figures/}}
\usepackage{amsmath}	
\usepackage{amssymb}	
\usepackage{multicol}        
\usepackage{bm}		
\usepackage{pdflscape}	
\usepackage{physics}

\usepackage{siunitx}
\usepackage{booktabs}
\usepackage{mathtools}
\usepackage{cleveref}
\usepackage{xcolor}
\usepackage{hyperref}

\usepackage[T1]{fontenc}
\usepackage{ae,aecompl}

\usepackage{mathptmx}

\definecolor{purple}{RGB}{200,0,200}

\title[Minidisk survival]{Survival of Binary Black Hole Minidisks During Late Inspiral: Spiral Wave Driven Accretion and Tidal Expulsion}

\author[M. J. Hatton et al.]{Marcus John Hatton$^{1}$\thanks{Contact e-mail: \href{hatton:mjhatto@clemson.edu}{mjhatto@clemson.edu}}, Troy Hesse$^{1}$, Jonathan Zrake$^{1}$
\\
$^{1}$Department of Physics \& Astronomy, Clemson University, Clemson, SC, USA.}

\date{\today}
\pubyear{2026}
\begin{document}
\label{firstpage}
\pagerange{\pageref{firstpage}--\pageref{lastpage}}

\maketitle
\begin{abstract}

We present a systematic numerical study to determine under what conditions the circum-component accretion disks (``minidisks'') in a black hole binary survive the late stages of inspiral until merger. This study is motivated by two types of systems: massive black hole binaries that have viscously decoupled from a circumbinary gas disk, and stellar-mass binaries where one component has retained a fossil gas disk from an earlier phase of mass transfer. We perform high-resolution, grid-based hydrodynamics simulations of black hole binaries surrounded solely by their minidisks, focusing on the rate at which gas either drains into the component black holes or leaks across the outer Lagrange points and enters circumbinary orbits. We find that spiral waves launched by the tidal field of the companion act as an $\alpha$-viscosity in the disks and can dominate the accretion process, especially toward the end of the inspiral. The effective $\alpha$-parameter associated with spiral waves increases radially outward in the minidisks, such that the accretion rate increases with the effective radius of the accretor (its innermost stable circular orbit), a dependence captured in an analytic model that we derive. The mass remaining in the minidisks at the time of the merger is thus sensitive to black hole spin, and may reach $\sim 10^{-4} M_\odot$ for maximally spinning black holes in a $10^7 M_\odot$ binary. A significant fraction of this gas is tidally ejected by the merger, analogously to the tidal tails that form at the end of a binary neutron star inspiral. However, the tidally expelled material loses kinetic energy by internal shocks and ultimately remains in orbit around, and subsequently accretes onto, the black hole merger remnant. From these outcomes, we predict a number of potential electromagnetic signals relevant to both stellar-mass and supermassive binary coalescences.

\end{abstract}


\section{Introduction}
\label{sec:Introduction}

The late inspirals and mergers of stellar-mass compact object binaries are now routinely observed by ground-based gravitational wave (GW) detectors in the LIGO-Virgo-KAGRA (LVK) network~\citep{abbott_observation_2016}. The vast majority of the LVK sources have so far been detected only in GWs~\citep{oates_swift_2021,becerra_ddoti_2021}, however there is strong evidence that many have merged in gas-rich environments, especially within the accretion flows of supermassive black holes in active galactic nuclei (AGN)~\citep{bartos_rapid_2017, ford_binary_2022,li_resolving_2024,kishor_joshi_binary_2025}. In particular, GW190521 was tentatively associated with a transient flare in an AGN~\citep{graham_candidate_2020} and event GW150914~\citep{connaughton_fermi_2016} has also been linked to a $\gamma$-ray counterpart detected by the \textit{Fermi} GBM instrument~\citep{perna_limits_2019}. The latter of these led to speculation about the presence of a \textit{fossil} gas disk around at least one of the merging holes -- one that perhaps survived from an episode of mass transfer in an earlier evolutionary phase of the progenitor binary system, a scenario which has been considered before~\citep{perna_short_2016}. If this fossil disk were to survive until the late inspiral, it might produce a luminous EM counterpart to the GW event.

Black hole binaries of much higher masses, $10^{4-7} M_\odot$, will be observed by future space-bourne GW interferometers (e.g. LISA) in the inspiral or ringdown phases~\citep{amaro-seoane_astrophysics_2023}, and these sources are expected to exist in gas-rich environments, likely surrounded by a circumbinary gas disk feeding circum-component \emph{minidisks}. Potential luminous emission coincident with the merger and associated with this gas configuration have been considered by a large number of theoretical studies~\citep[e.g.][]{armitage_accretion_2002,corrales_hydrodynamical_2010,krolik_estimating_2010,ryan_minidisks_2017,tang_late_2018,combi_minidisk_2022,bright_minidisc_2023,dorazio_observational_2023,clyburn_dynamics_2025,zrake_changing-look_2025,kim_recoil_2026}.

The purpose of the present study is to systematically examine the dynamics of circum-component gas disks in black hole binaries that spiral in by GW-driven orbital decay, in a controlled setting where the external supply of gas is removed. This setup is is directly motivated by the fossil-disk scenario for LVK sources descended from X-ray binaries, and is also informative about both stellar-mass black hole binaries embedded in AGN disks as well as massive black hole binaries with circumbinary disks, as both types of systems are expected to enter a stage in their late inspiral when their orbits contract faster than viscous processes can resupply gas to the minidisks -- so-called \emph{viscous decoupling}~\citep{milosavljevic_afterglow_2005,tang_late_2018,dittmann_decoupling_2023,zrake_changing-look_2025}.

A key dynamical question concerns the role of spiral density wave shocks in driving minidisk gas onto the black holes through the outwards transport of angular momentum. The dynamics of spiral density waves have been extensively studied theoretically and numerically, e.g. by~\cite{spruit_stationary_1987,savonije_tidally_1994,blondin_tidally-driven_2000,rafikov_protoplanetary_2016,ju_global_2016,xu_linear_2018,arzamasskiy_disk_2018}, although only more recently in the context of disks around black holes by~\cite{ryan_minidisks_2017,huang_disk_2025,dittmann_extreme-mass-ratio_2026,dyson_spiral_2026,r_eccentric_2026} and, to our knowledge, not for disks around black holes that are actively merging.

In the fossil-disk scenario, the disk is presumed to have cooled below the recombination temperature, rendering the gas unmagnetized and effectively inviscid. Nevertheless, even inviscid disks might be shifted onto the central object through spiral shocks driven by an orbiting companion~\citep{ryan_minidisks_2017,huang_disk_2025}. Accretion and its associated luminosity has been studied numerically for BBH systems in late-stage inspiral ~\citep{krauth_disappearing_2023,avara_accretion_2024,ennoggi_relativistic_2025}. The consensus is that accretion does ramp up as merger approaches, but the details of the emission this leads to are yet to be settled.

As well as being accreted, some of the minidisk gas may be shed during inspiral, likely through the binary's outer Lagrange points. Expelled gas that remains gravitationally bound to the binary would ``pollute'' the low-density cavity around it, building up a nearby circumbinary structure that would accrete onto the merger remnant, producing a faint afterglow. In the final orbit(s), a fraction of the residual minidisk gas may become gravitationally unbound and tidally ejected. Similar behaviours are observed in simulations of inspiralling binary star systems that lose mass~\citep{pejcha_binary_2016,hubova_kinematics_2019}.

More optimistically, if significant amounts of unbound gas are launched by the merger itself, this mechanism could operate analogously to the tidal ejection of material in the late stages of BNS mergers~\citep{nedora_spiral-wave_2019,kawaguchi_low-mass_2021}, which travels at a sizeable fraction of the speed of light and is thought to power the ``blue-kilonova'' component of GW170817~\citep{coulter_swope_2017,drout_light_2017}. Such an outflow could shock the surrounding medium (either the previously shed minidisk gas or gas in the surrounding medium, such as an encroaching circumbinary disk) and give rise to a transient similar to that predicted in~\citet{murase_ultrafast_2016} for a wind powered by a super-Eddington accretion event of a fossil minidisk in the late stages of a stellar-mass BBH inspiral.

In this work, we present results from simulating such systems. We first present simulations that measure the efficacy of spiral shocks at causing minidisk accretion for an orbiting, fixed-separation binary whilst varying the sink size and mass-ratio of the black holes, as well as the Mach number of the gas. Having modelled the accretion of the minidisk gas in the fixed-separation case, we use an analytic treatment to make predictions about how the minidisks' masses should evolve in time for an inspiralling binary.

For these simulations, we adopt a deliberately minimal physical setup: the binary and its two minidisks are modelled as having already decoupled from the circumbinary reservoir (or AGN flow), isolated in the pre-existing central cavity that the binary cleared earlier in its evolution.  We do not re-supply the minidisks from a larger surrounding disk. This is a conservative choice: it is possible that some mass-supply from the circumbinary disk continues even after the canonical viscous decoupling stage~\citep[e.g.][]{ennoggi_relativistic_2025}. We also account for the fact that some of the minidisk gas will accrete between decoupling and the start of our simulations, an amount that turns out to be significant. The configuration considered here therefore represents the minimal-mass state of the minidisks which gives lower-bound estimates of brightness. It also has the advantage of enabling us to cleanly identify any gas observed in the cavity as having originated in the minidisks themselves, rather than coming from a re-supplying circumbinary stream. Finally, we provide estimates of the brightness and timescale of light emitted by gas realising each fate (accreted, shed or ejected) in turn.

For all our results, we assess their dependence on the binary mass ratio, $q$ -- a parameter expected to span $q \approx 10^{-2}- 1$ for intermediate-mass ($10^4 - 10^7 M_{\odot}$) MBHBs~\citep{babak_science_2017}, and a tighter range for AGN-channel stellar BBHs~\citep{mckernan_monte_2020}. We also vary the numerical sink size of our black holes, which is the radius within which gas is rapidly removed from the domain and is often considered a proxy for the innermost-stable-circular-orbit (ISCO) of a black hole in non-relativistic simulations like ours. The physical size of the ISCO depends on the spin of a black hole, and we choose our range of numerical sink sizes to reflect this. Finally, we vary the Mach number over a range $\mathcal{M} = 5-15$ to investigate how gas thermodynamics affects the spiral wave strength.

This paper is organised as follows: in~\cref{sec:physical_picture} we describe the physical scenario we are simulating and in~\cref{sec:numerical_setup}, the tools we are using to do so; in~\cref{sec:results} we present the results of our simulations, describing the fates of the minidisks' gas. Based on the outcomes we observe, we calculate the electromagnetic emission that this gas would produce in~\cref{sec:luminous_signatures}. We make concluding remarks in~\cref{sec:conclusions} and attempt to answer the questions we have posed in this introduction.

\section{Physical Picture}
\label{sec:physical_picture}

\subsection{Gravitational-wave-driven Inspiral}

Late in the inspiral phase, gravitational waves start to carry away enough energy and angular momentum that they become the dominant driver of the (decaying) orbital evolution. In this case, we may therefore evolve the binary separation, $a(t)$, according to the post-Newtonian analytic formula given by the quadrupole approximation \citep{peters_gravitational_1964} which reads
\begin{equation}
    a(t) = a_0(1-t/\tau)^{1/4}
    \label{eq:peters64}
\end{equation}
\noindent
where $\tau = a_0^4/4\beta$ is the total GW inspiral time, $\beta\equiv(64/5)(G^3/c^5)M_1M_2(M_1+M_2)$ and $M_1$, $M_2$ are the masses of the two black holes. $G$ is Newton's gravitational constant and $c$ is the speed of light in a vacuum.

The GW-driven inspiral timescale is therefore
\begin{equation}
  t_{\rm GW} \equiv \dot{a}/a = \frac{5}{256} \frac{a^4}{M_{\rm bin}^3} \frac{(1+q)^2}{q}
\end{equation}
where $q = M_2 / M_1$ is the ratio of the lighter black hole's mass to the heavier black hole's mass.

\subsection{Viscous Decoupling}

Gas surrounding a black hole binary will evolve viscously on a timescale given by
\begin{equation}
  \label{eq:visc_time_general}
  t_{\rm visc}(r) = \frac{2}{3}\frac{r^2}{\nu}
\end{equation}
where $r$ is the distance of the gas from the binary and $\nu$ is the kinematic viscosity of the gas. If this timescale is comparable to or less than the timescale of gravitational wave inspiral, gas can viscously relax and follow the binary as its orbit evolves.

Massive black hole binaries (MBHBs) and stellar-mass binaries in gas-rich AGN may be surrounded by a circumbinary disk (CBD) of gas~\citep{mayer_rapid_2007,bogdanovic_electromagnetic_2022,lai_circumbinary_2023}. If the viscosity of this gas can be modelled as an $\alpha$-viscosity, then its kinematic viscosity is determined by the $\alpha$-parameter, the sound speed of the gas, $c_s$, and its local orbital angular velocity, $\Omega$, by $\nu = \alpha c_s^2/\Omega$. The latter two quantities are also related to the local Mach number of the gas, $\mathcal{M}$, via $\mathcal{M} = r \Omega / c_s$ and for Keplerian rotation of the gas, $\Omega^2 = GM/r^3$, where $M$ is the mass of the object about which the gas orbits. The Mach number is also related to the aspect ratio of the disk, $h$, which is the ratio of its scale height to its radial extent ($h \equiv H/r$) by $h = 1/\mathcal{M}$. This leads to the expression
\begin{equation}
    t_{\rm visc}(r) = \frac{2}{3}\frac{1}{\alpha h^2} \sqrt{\frac{r^3}{GM}}\,
    \label{eq:visc_time}
\end{equation}
for gas surrounding a binary.

It has been shown that a black hole binary carves out a low-density cavity within the CBD of size $2-3$ times the binary separation~\citep{pringle_properties_1991,milosavljevic_afterglow_2005} such that the inner rim of the CBD sits at $r \sim 2-3\,a$. Because the GW-driven inspiral timescale ($t_{\rm GW} \propto a^4$) decreases more sharply than the viscous timescale of the gas ($t_{\rm visc} \propto a^{3/2}$), a decoupling between the binary (and its minidisks) from the CBD is expected when $t_{\rm visc} \sim t_{\rm GW}$. After this, feeding of the minidisks by gas streams from the CBD is heavily suppressed.

We estimate the decoupling separation, $a_{\rm dec}$, to occur when $t_{\rm visc}(r=2a) \approx t_{\rm GW}$ such that  $a_{\rm dec}$ is given by
\begin{equation}
    a_{\rm dec} \approx 33\,r_{\rm g}\,\left(4\eta\right)^{2/5}
      \left(\frac{\alpha}{0.1}\right)^{\!-2/5}
      \left(\frac{h}{0.1}\right)^{\!-4/5}
    \label{eq:a_dec}
\end{equation}
where $r_{\rm g} \equiv G M_{\rm bin} / c^2$ is the gravitational radius associated with the binary mass $M_{\rm bin}$. Note that $4\eta = 1$ for an equal-mass binary. Equivalent formulae  have been obtained by e.g.~\cite{milosavljevic_afterglow_2005,dittmann_decoupling_2023,clyburn_dynamics_2025,zrake_changing-look_2025}.

\subsection{Estimating the Minidisks' Masses}
\label{sec:minidisk_masses}

Taking the CBD to feed the binary at its Eddington rate up to decoupling, each minidisk holds the gas it accretes over its viscous time, so that their combined mass is
\begin{align}
    &M_{\rm dec} \equiv \dot{M}_{\rm Edd}\,t_{\rm visc}(r_{\rm out}) \notag \\
    &\approx 1.4\times10^{-2}
      \left(\frac{0.1}{\eta_{\rm r}}\right)
      \left(\frac{M_{\rm bin}}{10^7 M_\odot}\right)^{\!2}
      \left(\frac{\alpha}{0.1}\right)^{\!-8/5}
      \left(\frac{h}{0.1}\right)^{\!-16/5} M_\odot,
    \label{eq:M_MD}
\end{align}
where $t_{\rm visc}(r_{\rm out})$ is given by~\cref{eq:visc_time} evaluated at the outer edge of a minidisk that fills its black hole's Roche lobe ($r_{\rm out}\approx0.38\,a_{\rm dec}$) hence $t_{\rm visc}(r_{\rm out})\approx 4\times10^4\,r_{\rm g}/c$ for an equal-mass binary with $\alpha = h = 0.1$. We omit a mass-ratio dependence in~\cref{eq:M_MD} as it is mild: the total reservoir of gas mass falls by only $30\%$ between $q=1$ and $q=0.1$. In obtaining this estimate, we also confirm that $M_{\rm dec}\ll M_{\rm bin}$ throughout the relevant binary mass range and hence that neglecting the self-gravity of the gas is an accurate approximation to make.

Any transient powered by the minidisk gas has an energy budget on the order of $\eta_{\rm r}M_{\rm dec}c^2 = L_{\rm Edd}\,t_{\rm visc}(r_{\rm out})$, where $\eta_{\rm r}$ is the radiative efficiency of the accreting gas. This could lead to super-Eddington luminosities only by releasing that energy over a time shorter than $t_{\rm visc}(r_{\rm out})$.

After decoupling, the minidisks will continue to drain viscously, leading to a reduction in their mass between decoupling and merger. On its own, viscous draining results in $\approx 2.5\%$ of the decoupling mass, $M_{\rm dec}$, surviving until merger -- a value independent of both $\alpha$ and $h$. This is because larger $\alpha$ and $h$ values lead to later decoupling but more rapid accretion post-decoupling, and the two effects cancel. Viscous draining leads to $\approx 3-8 \, \%$ of the minidisks' decoupling mass surviving until the start of our simulations, a range that does depend on $\alpha$ and $h$. We take account of this effect when calculating luminosities in~\cref{sec:luminous_signatures}.

We also note that this decline in minidisk mass post-decoupling is most relevant to binaries embedded in warm, gas-rich environments such as AGN. Stellar-mass binaries with a fossil disk do not undergo such decoupling from a CBD -- their mass will instead be set earlier in their life cycle, during the period of mass transfer from their progenitor donor star. A circum-component fossil disk that is very cold and inviscid should lose very little of its mass through accretion, but may shed mass through its outer Lagrange points as its orbit, and hence Roche lobes, shrink.

\subsection{Survival of the Minidisks}

It has been found~\citep{bright_supermassive_2024} that when the Hill sphere of a black hole is comparable to, or smaller than, the innermost-stable-circular-orbit (ISCO) of gas orbiting it, minidisks will not form from gas delivered to the binary from the CBD. We therefore anticipate that because the tidal truncation radius of a black hole in a binary ultimately becomes proportional to the binary separation (which shrinks throughout inspiral), a critical binary separation will exist below which the minidisks do not survive.

For a Schwarzschild black hole, the radius of the ISCO is thrice the Schwarzschild radius or six times the gravitational radius of the black hole, $r_{\rm ISCO} = 3R_S = 6GM/c^2$. Black holes with prograde spins have smaller ISCOs -- as small as $r_{\rm ISCO} =0.5R_S = GM/c^2$ for maximally-spinning Kerr black holes. We therefore expect that the time of minidisk disappearance ought to be sensitive to the spin of the black hole through its effect on the ISCO.

Binaries that undergo prolonged accretion episodes, such as the components of LISA binaries, may have high prograde spins with dimensionless spin parameter $\chi \gtrsim 0.9$~\citep{bogdanovic_alignment_2007,berti_cosmological_2008}. Merging stellar-mass binaries whose gravitational waves have been detected by the LIGO–Virgo–KAGRA collaborations often contain lower-spin black holes~\citep{abbott_population_2023}, but there also is now strong evidence of a sub-population of stellar-mass binaries formed by hierarchical mergers in AGN that have high spins, and angular momenta aligned with the binary's~\citep{li_aligned_2026}.

For our inspiral simulations, we choose parameters that model black holes with a range of ISCO radii spanning $0.05 \to 1.0 \,R_{\rm S}$. The upper end of this range corresponds to the ISCO of a Kerr black hole with dimensionless spin parameter $\chi \approx 0.94$. The lower end of this range corresponds to a black hole with an unphysically-large spin (supra-maximal). This range therefore targets parameters relevant to the LISA and LVK binary populations whilst also enabling us to explore the mechanisms that lead to the survival (or disappearance) of minidisks across a broad parameter space. We make sure to clearly communicate which of our results come from simulations of systems that could exist in nature in~\cref{sec:results,sec:luminous_signatures}.

\section{Numerical Setup}
\label{sec:numerical_setup}

\subsection{Orbital Motion \& Hydrodynamics}
\label{sec:orbital_motion_hydro}

We employ the \texttt{Sailfish}~\citep{zrake_sailfish_2024} code for our GPU-enabled, grid-based hydrodynamical simulations. Several previous works have used this code to perform simulations of massive black hole binaries~\cite{tiede_gas-driven_2020,zrake_equilibrium_2021,krauth_disappearing_2023,krauth_self-lensing_2024,duffell_santa_2024,zrake_changing-look_2025,clyburn_dynamics_2025,delaurentiis_relativistic_2025,nair_stochastic_2026} with accompanying gas. Here, we will give a brief synopsis of its capabilities, as well as the specific setup that we have created for the purposes of studying the minidisks' late-stage behaviour.

The black holes in our simulations are modelled as gravitating Newtonian point particles surrounded by a sink region, the details of which are given below. We make use of two simulation modes: one in which the binary performs circular orbits with a separation between the components that does not evolve in time, and a second in which the binary spirals inwards and the component separation evolves according to~\cref{eq:peters64}.

To describe the gas in our simulations, the code solves the vertically-integrated Newtonian fluid equations in the thin-disk limit where the scale height of the disk, $H$, is far smaller than its radial extent, $r$, ($h \equiv H/r \ll 1$) and the disk is symmetric about its mid-plane ($z=0$). This leads to conservation equations for the surface density, $\Sigma$, as well as the vertically-integrated momentum and energy, which are
\begin{subequations}
  \begin{align}
    \frac{\partial \Sigma}{\partial t} + \nabla_j \left( \Sigma v^j \right) &= S_\Sigma, \\
    \frac{\partial}{\partial t} \left( \Sigma v_i \right) + \nabla_j \left( \Sigma v^j v_i + \delta_i^{\, j} \mathcal{P} \right) &= g_i + \nabla_j \tau_i^{\, j}
    \\
    \frac{\partial E}{\partial t} + \nabla_j \left[ (E + P) v^j \right] &= v^j g_j + \nabla_j \left( v_i \tau^{\, j}_i \right)
  \end{align}
  \label{eq:hydro_eqs}
\end{subequations}
where $\mathcal{P}$ is the vertically-integrated pressure, $v^i$ is the mid-plane horizontal fluid velocity, $E=\Sigma \epsilon + (1/2)\Sigma v^2$ is the vertically-integrated energy density, $\epsilon$ is the specific internal energy density at the mid-plane of the disk, $g_i$ is the vertically-integrated gravitational force density and $S_{\Sigma}$ is the mass-sink of the black holes, described below. In addition, $\tau^j_i = \Sigma \nu \left( \nabla_i v^j + \nabla^j v_i - (2/3)\delta^j_i \nabla_k v^k\right)$ is the viscous stress tensor with zero bulk viscosity, $\nu = \alpha c_s^2 / \tilde \Omega$ is a logical generalization of a single-BH model, given by $$\tilde \Omega^2 = G \left(\frac{M_1}{r_1^3} + \frac{M_2}{r_2^3} \right),$$ where $r_i$ is the distance from component $i$. This reduces to $\Omega = \sqrt{G M_i/r_i^3}$ within minidisk $i$ and to $\sqrt{G M_{\rm bin}/r^3}$ far outside the binary. The gas obeys a locally-isothermal equation of state, so the sound speed is set by the local potential, $$c_s^2 = \frac{\Gamma p}{\Sigma} = \frac{G}{\mathcal{M}^2}\left(\frac{M_1}{r_1} + \frac{M_2}{r_2}\right).$$

The code supports using either a Cartesian grid or a logarithmic-polar grid (where the radial extent of the cells grows exponentially with distance from the grid's origin). The polar grid allows us to perform simulations with very large domains that are still computationally efficient. The Cartesian grid removes any chance of interference from the central excision present in polar grid simulations. We make use of both in this work.

Whilst we do not solve the equations of electromagnetism coupled to hydrodynamics (magnetohydrodynamics), we may include an $\alpha$-viscosity prescription to mimic the dissipative effect of turbulence induced by the magneto-rotational instability in the minidisks. General-relativistic magnetohydrodynamic simulations find that the type of disk we simulate here are generally dominated by Reynolds stresses over Maxwell ones~\citep{avara_accretion_2024} which lends justification to our choice to not directly model this physics.

Each black hole has a sink radius, $r_{\rm sink}$, sets the region within which gas is rapidly removed from the domain. Specifically, the source term $S_\Sigma$ in~\cref{eq:hydro_eqs} is given by $$S_\Sigma = - \frac{\Sigma}{\tau_{\rm sink}} e^{(r_i/r_{{\rm sink}})^2}$$ where $\tau_{\rm sink} \ll 1$. The sink radius is a proxy for the ISCO of the black hole, which in turn depends on the spin of black hole, as discussed in~\cref{sec:physical_picture}. This is how we model spin-effects in our non-general-relativistic simulations. We set the sink radii in units of the black holes' Schwarzschild radii, $R_{\rm S,i} = 2GM_i/c^2$, such that they scale with the black holes' masses and hence remain a fixed fraction of the ISCO radii, even as the binary mass ratio varies. 

\subsection{Initial Data}

For our equal-mass binaries, we set the minidisks' initial outer radii to be $r_{\rm out}(t_0) = 0.2\,a_0$, where $a_0 \equiv a(t_0)$ is the initial separation of the binary (which remains constant in our fixed-separation simulations). As we vary the mass-ratio, we scale the minidisks' initial outer radii as $r_{\rm out} \propto M_i^{1/3}$, where $M_i$ is a binary component mass, such that they are always confined well inside the tidal truncation radius of their black hole at the start of the simulation (this scaling comes from the Hill sphere definition). All our inspiral simulations start at a time $t_0=-1500 r_{\rm g}/c$ before merger, firmly in the post-decoupling stage. For an equal-mass binary, this corresponds to an initial separation of $a_0 \approx 11r_{\rm g}$.

As shown in~\cref{sec:minidisk_masses}, the total minidisks mass $M_{\rm disk}$ is small compared to the binary mass, $M_{\rm bin}$ ($M_{\rm disk} \ll M_{\rm bin}$), so that we may neglect the self-gravity of the gas. As a result, the normalization of the surface density, $\Sigma$, does not affect the simulation results and is arbitrary. We set the two minidisks' initial surface densities equal to each other.

The gas in the disks has a Keplerian rotation profile such that, in the frame of its black hole, the radial velocity of gas $v_{r} = 0$ and the azimuthal velocity $v_{\phi} = \sqrt{G M_i/r_i}$, where $i=1,2$ hence $M_i$ is the mass of each black hole and $r_i$ is the radial distance of a field point from the centre of each black hole. The disks are given a kick velocity matching the initial velocity of the black hole which they surround. Unless otherwise stated, the gas orbits the black holes in a prograde direction with respect to the binary orbit. We do perform simulations with retrograde disks and report results from those in~\cref{sec:gas_fates} as well.

The atmosphere outside of the disks ($r>a/2$) has a surface density $\Sigma_{\rm atm} = 10^{-6} \,\Sigma_0$ and a Keplerian rotation profile such that $v_{r,\rm atm} = 0$ and $v_{\phi, \rm atm} = \sqrt{G M_{\rm bin}/r}$ where $r$ is the distance of a field point from the origin of the grid. Atmosphere between the disks ($r\leq a/2$) has the same density but zero velocity. We varied this atmosphere prescription and found that our results were insensitive to it.

\subsection{Simulations with Ballistic Particles}
In order to gain insight about the results of our hydrodynamics simulations, especially regarding the tidal expulsion of gas parcels from the single black hole orbits, we have also carried out complementary simulations with ballistic test particles in the time-varying gravitational potential of the same binaries used in the hydrodynamics models. This ballistic particle code utilizes a second-order, symplectic Leapfrog integrator to evolve the test particles' positions and velocities. 

\section{Simulation Results}
\label{sec:results}

Our results are obtained from a suite of simulations selected to identify where the gas in minidisks ends up throughout the late inspiral, after the binary has viscously decoupled from the circumbinary disk. Although some gas is found to reach minidisks after the formal decoupling time \cite[e.g.][]{farris_binary_2014, dittmann_decoupling_2023, zrake_changing-look_2025}, total subtraction of the circumbinary gas from the simulation enables an exact inventory of the fate of the minidisk gas in the late inspiral.

Specifically, a gas parcel must arrive at one of three fates: it is either (1) accreted to a black hole, (2) shed onto a circumbinary orbit, or (3) ejected, becoming gravitationally unbound from the binary. We expect that all three channels will be affected by the evolution of the binary's orbit during inspiral. For example, we anticipate that leakage of gas across the outer Lagrange points will result from the orbit contracting faster than the minidisks can viscously relax to remain within their Roche lobes. Thus in \cref{sec:fixed-sep} we hold the orbital separation fixed to suppress any leakage, and get a precise measurement of the rate of gas accretion into the black holes. In \cref{sec:gas_fates} we re-enable the orbital contraction, determining first how this affects the accretion rate during inspiral. We then examine how much of the gas is shed onto circumbinary orbits, paying particular attention to the final few orbits when gas can be flung more violently, being at least temporarily gravitationally unbound.

\subsection{Fixed-Separation Binaries} \label{sec:fixed-sep}

\begin{figure}
    \centering
    \includegraphics[]{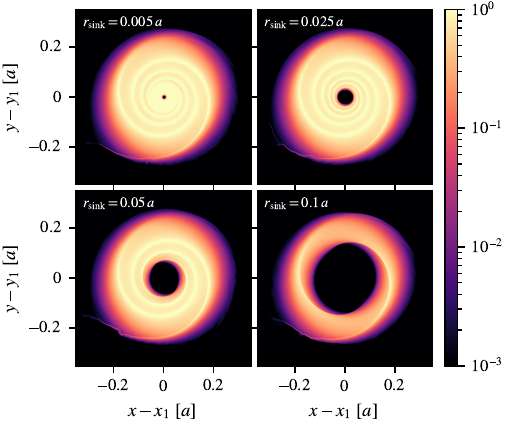}
    \caption{The surface density of gas around one of the black holes in a fixed-separation, equal-mass binary after one orbit, for four simulations each with a different sink size. Spiral density waves have formed, which are wound tightly at small radii.}    \label{fig:MDs_binary}
\end{figure}

In our fixed-separation simulations, accretion still occurs even without the inclusion of a viscous term and is driven by outward angular momentum transport at shocks that form along the spiral density waves raised by the companion's tidal field. The two-armed spiral density waves that form in the disks can be seen in~\cref{fig:MDs_binary}, which shows the gas' density after one binary orbit. We define the quantity $k_{\rm drain}$ by the equation
\begin{equation}
      \label{eq:fundamental_drain_eqs_a}
      \dot{M}_{\rm disk}(t) = -k_{\rm drain}M_{\rm disk}(t)
\end{equation}
such that it is the fraction of a minidisk's mass that is accreted per unit time (equivalent to per orbital period here). We find for fixed-separation binaries that $k_{\rm drain}$ is constant in time and hence \cref{eq:fundamental_drain_eqs_a} can be trivially integrated to give the exponential decay of the minidisk masses: $M_{\rm disk}(t) = M_{\rm disk}(t=0) \, e^{-k_{\rm drain} t}$.

\begin{figure}
    \centering
    \includegraphics[scale=1.00]{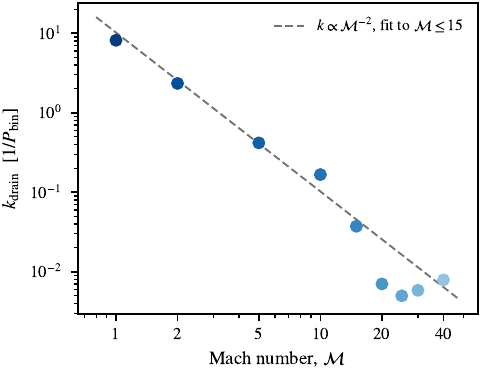}
    \caption{The effect of varying Mach number on the rate of mass-accretion for a fixed-separation binary. Larger Mach numbers cause slower mass-loss because the shocks created by the spiral density waves are weaker and less dissipative.
    }
    \label{fig:k_drain_vs_Mach}
\end{figure}

$k_{\rm drain}$ may be related to the characteristic viscous timescale of the minidisks, $t_{\rm visc}$, and therefore to the effective viscosity of the spiral waves, $\nu_{\rm eff}$, by~\cref{eq:visc_time_general} such that $k_{\rm drain} \propto t_{\rm visc}^{-1} \propto \nu_{\rm eff}$ . We find that $k_{\rm drain} \propto \mathcal{M}^{-2}$ i.e. it scales inversely with the square of the Mach number (at least until a viscosity floor is reached -- see~\cref{fig:k_drain_vs_Mach}). Hence, because $k_{\rm drain} \propto \mathcal{M}^{-2} P_{\rm bin}^{-1} \propto c_s^2/\Omega$ and $\nu = \alpha c_s^2/\Omega$ is the usual alpha-viscosity relation, we conclude that the spiral waves are generating an alpha-like viscosity in the minidisks. We therefore define $\alpha_{\rm eff} = \alpha_{\rm spiral} + \alpha$ as the sum of the spiral waves' contribution and the usual alpha-viscosity parameter, the latter of which we set to zero unless otherwise stated. We arrive at the equation
\begin{equation}
      \label{eq:fundamental_drain_eqs_b}
      k_{\rm drain}
      \propto \frac{1}{t_{\rm visc}}
      = C \frac{\alpha_{\rm eff}}{\mathcal{M}^2} P_{\rm bin}^{-1},
\end{equation}
where $C$ is a constant with a best-fit value (to the simulation data) of $C=200 \pm 25$. Although this value may seem large, it results in the characteristic viscous timescale of the disk being a factor of two-to-three times smaller than the viscous time at its outer edge predicted by~\cref{eq:visc_time_general}, i.e. $ k_{\rm drain} \sim 2-3 \times t^{-1}_{\rm visc}(r_{\rm out})$. This implies that the characteristic viscous timescale of the disks is set by a region within the disk, a finding that aligns with a picture of spiral-wave-driven accretion that we expand upon below.

\begin{figure}
    \centering
    \includegraphics[scale=1.0]{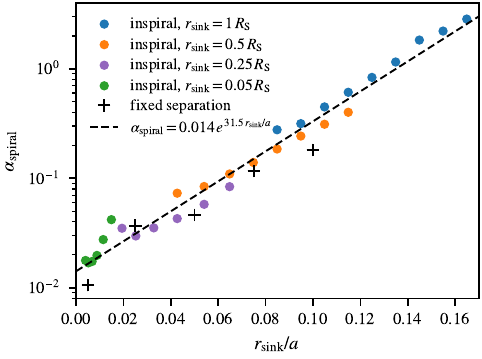}
    \caption{The spiral wave
    alpha viscosity's dependence on the sink size:binary separation ratio. The datapoints are sampled at a range of $r_{\rm sink}/a$ values, from a combination of fixed-separation and inspiral simulations. The relationship between the two is governed by the empirical formula $k_{\rm drain} = A e^{B (r_{\rm sink}/a)}$ where $A=0.014$ and $B=31.5$ are the fitted constants used here.}
    \label{fig:alpha_spiral_vs_x}
\end{figure}

When measuring $\alpha_{\rm spiral}$, we find that its value  depends exponentially on the ratio of the sink radius to binary separation, with the former measured in units of the black hole's Schwarzschild radius and the latter in units of the binary's gravitational radius. See~\cref{fig:alpha_spiral_vs_x} which shows this trend for both fixed-separation and inspiralling binaries, where it holds over several orders of magnitude. Defining $x = (r_{\rm sink}/R_S) \cdot (r_g / a)$, this means that
\begin{equation}
    \label{eq:fundamental_drain_eqs_c}
    \alpha_{\rm spiral} = A(q) \, e^{Bx}.
\end{equation}
$A$, $B$ and $C$ are parameters we fit to the simulation data, which have best-fit values $A(q=1)=0.015 \pm 0.001$, $B=30.0 \pm 2.0$. The value of $A(q=1) = 0.015$ represents the zero-sink-radius limit of $\alpha_{\rm spiral}$ for an equal-mass binary. An effective alpha parameter of order $0.01$ was also found by~\cite{ryan_minidisks_2017} and~\citep{huang_disk_2025} for spiral shock waves acting in a black hole minidisk.

\begin{figure}
    \centering
    \includegraphics[scale=1.00]{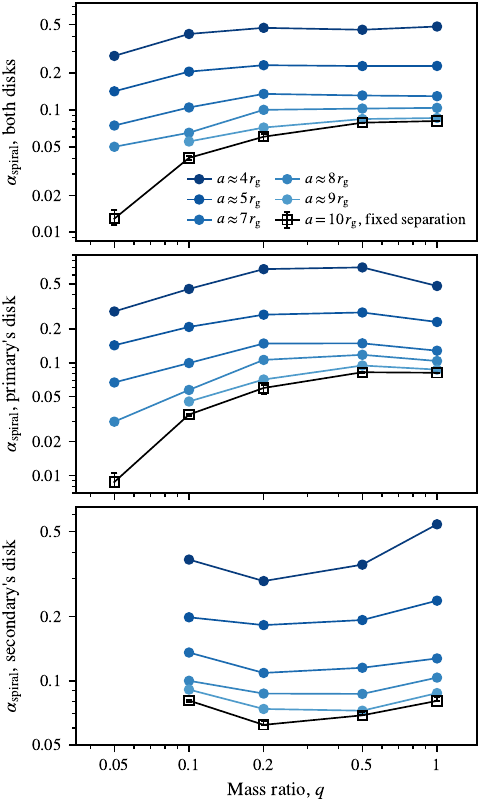}
    \caption{Values of $\alpha_{\rm spiral}$ in the minidisks at fixed-separation and throughout inspiral for different binary mass-ratios. We omit the secondary disk's $q=0.05$ data as gas shedding becomes significant enough to compete with accretion.}
    \label{fig:alpha_spiral_vs_q_at_xs}
\end{figure}

The dependence of $\alpha_{\rm spiral}$ on the binary mass-ratio, $q$, is absorbed into $A(q)$ and shown in~\cref{fig:alpha_spiral_vs_q_at_xs}. There is a fairly strong dependence of $\alpha_{\rm spiral}$ on $q$ within each disk (middle and bottom panels), with the trend in the primary disk being opposite to that in the secondary. This means that the weighted sum of the two (top panel) generally has a very mild $q$-dependence. Hence, to leading order the total mass accretion rate during inspiral depends on $q$ through its indirect effect on the binary separation, $a(t)$.

We believe the exponential dependence of $\alpha_{\rm spiral}$ on sink radius arises because $\alpha_{\rm spiral}$ does not act uniformly at each radius. A radial dependence to the strength of spiral density wave shocks has been found before~\citep{savonije_tidally_1994,blondin_tidally-driven_2000}, and has been attributed to the tighter winding of the spirals at smaller radii~\citep{ju_global_2016} as well as to the non-linear damping of the waves as they propagate inwards from where they are launched~\citep{arzamasskiy_disk_2018} at the edge of the disk. Indeed, in simulations with a very small sink size (e.g. $r_{\rm sink}/a = 0.01,0.005$) we witness a build-up of matter at the inner edge of the disk, just outside the sink, similar to what~\cite{savonije_tidally_1994} observed for disks with no sink.

Our simulations with an explicit, radially uniform $\alpha=0.1$ provide a control to test this hypothesis: with the same sinks and tidal truncation, the $\alpha$ contribution to $k_{\rm drain}$ changes by a factor of only $\sim1.3$ between $r_{\rm sink}=0.25$ and $1.0\,R_S$, whereas $\alpha_{\rm spiral}$ changes by more than an order of magnitude. This points to an $\alpha_{\rm spiral}$ that rises steeply with radius, so that the inner disk transports angular momentum least efficiently and limits the draining; a larger sink removes more of this inefficient region. We do not have an explanation for the exponential dependence of $\alpha_{\rm spiral}$ on $r_{\rm sink}/a$ that we observe here, and we will defer a deeper investigation of this matter, as well as its $q$-dependence, to a future study.


\subsection{The Fates of the Gas During Inspiral}
\label{sec:gas_fates}

We present results from a suite of inspiral simulations with black hole sink sizes $r_{\rm sink} \in \{0.05, 0.25,0.5,1.0 \} R_S$, where $R_S$ is the Schwarzschild radius of a component black hole. We mostly focus on results from our $r_{\rm sink} = 0.5 R_S$ and $r_{\rm sink} = 1.0  R_S$ simulations, which correspond to the ISCOs of extremal-Kerr ($\chi=1.0$) and rapidly spinning ($\chi \approx0.94$) black holes. Smaller sink sizes are therefore physically unrealistic, but are still useful for establishing the physical mechanisms by which gas is either accreted, shed, or ejected. We also study the impact of varying the mass-ratio of the two black holes in our simulations. We perform simulations with mass-ratio values $q \in \{0.05, 0.1, 0.2, 0.5, 1.0\}$.

\begin{figure*}
    \centering
    \includegraphics[scale=1.0]{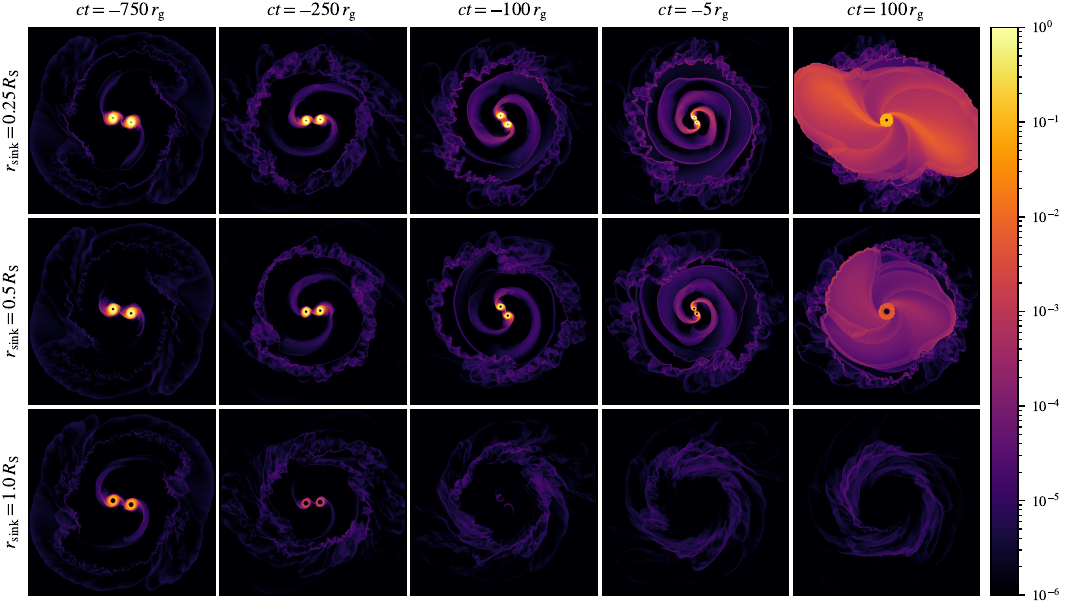}
    \caption{The surface density of gas in the $x$-$y$ plane at five representative times during inspiral, for three different sink sizes. Smaller sink sizes (corresponding to faster-spinning black holes) cause the minidisks to persist longer, and for more gas to be expelled prior to, and by, the merger. All simulations are performed on a Cartesian mesh with $\mathrm{d}x = 0.05\,r_{\rm g}$ and total extent $[-100,+100]r_{\rm g}\times [-100,+100] r_{\rm g}$, half of which is shown here.
    }
    \label{fig:inspiral_snapshots}
\end{figure*}

\Cref{fig:inspiral_snapshots} shows the surface density of gas in our simulations at five representative times throughout inspiral, for three different sink sizes. \Cref{fig:mass_vs_time_inspiral} shows time series of the amount of mass that either remains (top panel) in the minidisks, has been shed from them (middle panel), or is unbound (bottom panel). \Cref{fig:DustMassFatesTime} shows the same quantities for our particle simulations. Finally,~\cref{tab:gas_fates} gives a quantitative summary of the fates of the gas at merger.
\subsubsection{Accretion of minidisk gas}
\label{sec:minidisk_accretion}

\begin{figure}
    \centering
    \includegraphics[]{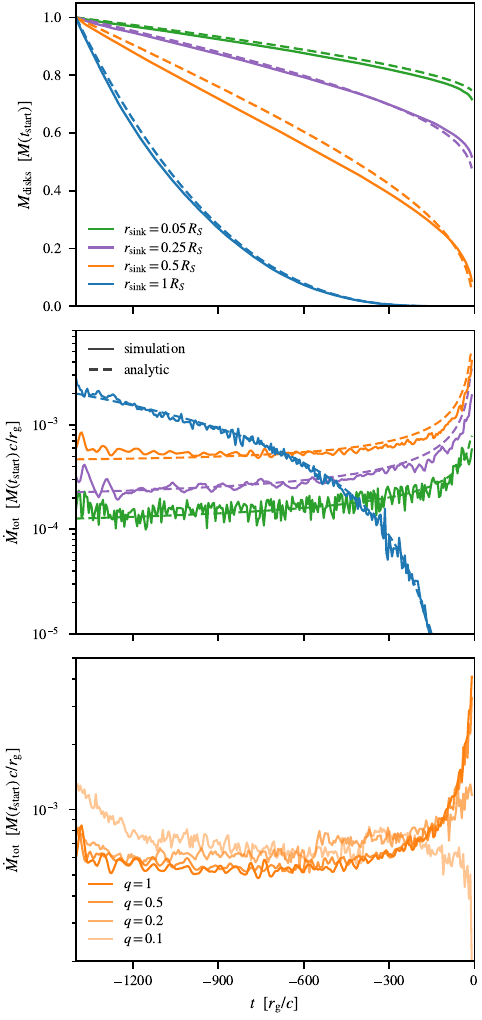}
    \caption{Time series of the total minidisk mass (top panel) and the mass accretion rate for different sink sizes (middle panel) and for different mass-ratios (bottom panel). Analytic predictions according to the model derived in Appendix~\ref{app:decay_law} are shown for the top and middle panels, where strong agreement is seen.
    }
    \label{fig:mass_vs_time_inspiral_analytic_fits}
\end{figure}

The minidisks decrease greatly in mass throughout the inspiral because they accrete onto the black holes. The rate of their fractional draining ($\dot{M}/M$) is slow at first but increases sharply as merger approaches. This acceleration occurs because the tidal forces driving the spiral density waves strengthen as the binary separation shrinks, giving a larger effective viscosity to the gas and causing faster accretion onto the black holes. The evolution of the disks' masses and their accretion rates are well-described by integrating-in-time~\cref{eq:fundamental_drain_eqs_a} using the form of $k_{\rm drain}$ (\cref{eq:fundamental_drain_eqs_b}) and $\alpha_{\rm spiral}$ (\cref{eq:fundamental_drain_eqs_c}) that we derived for the fixed separation case. See Appendix~\ref{app:decay_law} for a detailed derivation and~\cref{fig:mass_vs_time_inspiral_analytic_fits} for a comparison between our simulation data and the predicted analytic curves.

The effective viscosity produced by the spiral waves increases throughout inspiral as $r_{\rm sink}/a(t)$ grows. For our fiducial run with $r_{\rm sink} = 0.5 \,R_S$ and $q=1.0$, its value in the first half of the simulated inspiral time is in the range $\alpha_{\rm spiral} \lesssim 0.1$. This explains why adding explicit $\alpha$-viscosity to the gas with $\alpha=0.1$ substantially accelerates the draining of the minidisks. Close to merger, it has grown to $\alpha_{\rm spiral} \gtrsim 0.3$, overtaking the strength of the explicit alpha-viscosity.

For our largest sink size, corresponding to a rapidly rotating black hole, the ratio $r_{\rm sink}/a(t)$ (and hence $\alpha_{\rm spiral} \propto e^{B\, r_{\rm sink}/a(t)}$) is already large enough that the disks are fully depleted by merger, regardless of viscous prescription. This is consistent with previous results of~\cite{krauth_disappearing_2023} who found that non-spinning black holes' minidisks disappear several orbits before merger.

Any gas that still remains when the black holes' tidal truncation radii approach the sink radius -- our proxy for the ISCO -- drains rapidly, on a dynamical timescale, confirming our expectation laid out in~\cref{sec:physical_picture}.  This happens only for our largest sink size ($r_{\rm sink} = 1.0 \,R_{\rm S}$) with $\mathcal{M}=15$, where the remaining minidisk mass falls by a factor $10^3$ between $t \approx -50 r_g/c$ and $t \approx -25 r_g/c$, coinciding with when the ratio of the Hill sphere radius to the sink radius reaches $\sim 1$. For all other simulations either this condition occurs essentially at merger ($t \approx -1.5 r_g/c$ for $r_{\rm sink}=0.5 \,R_{\rm S}$) or there is only negligible mass left when the condition is reached.

When at least \textit{some} of the minidisk gas survives until merger, increasing the Mach number increases this amount, as it slows accretion during inspiral. This is because the spiral density waves are less dissipative in colder disks, an effect that has been observed by others, e.g.~\citep{savonije_tidally_1994,blondin_tidally-driven_2000}. We note, however, that minidisk formation itself is suppressed for circumbinary gas with high Mach numbers~\citep{tiede_suppressed_2025}.

Smaller mass ratios leave less gas present at merger -- see~\cref{fig:mass_vs_time_inspiral} and \cref{tab:gas_fates}. This may be counter-intuitive as binaries of more unequal masses typically have smaller $\alpha_{\rm spiral}$ values at a given separation -- see~\cref{fig:alpha_spiral_vs_q_at_xs}. Rather, it is because their gravitational-wave inspiral is slower: at a given separation they have more orbits remaining before merger ($\propto1/\eta$), so their disks spend longer draining at every separation. Starting at a fixed time also places them at smaller initial separations ($a\propto\eta^{1/4}$), where $\alpha_{\rm spiral}$ is already larger.

Our particle simulations have no sinks nor viscous stresses and cannot therefore accrete. The retained fractions shown in~\cref{fig:DustMassFatesTime} are defined as those particles with $r \leq 0.3 \, a(t)$ and are simply one minus the fractions that have been shed.

\subsubsection{Shedding of minidisk gas}

\begin{figure*}
    \centering
    \includegraphics[scale=1.0]{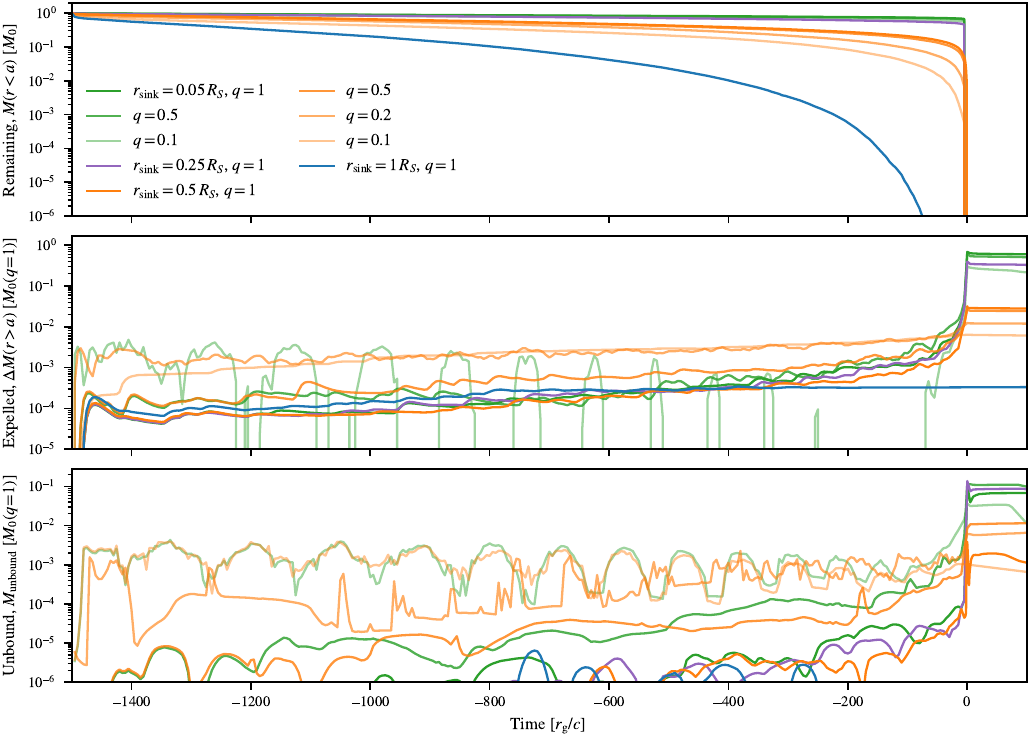}
    \caption{The time series of mass either inside (top panel) or outside (middle panel) the minidisks during the inspiral. The condition for being inside the minidisks in that the gas has a radius $r < 1.0a$, where $a(t)$ is the (time-dependent) binary separation and the radial distance is measured from the midpoint of the binary. We vary the sink radius of the black holes and the mass-ratio of the binary. Slower depletion of the minidisks and more gas expulsion occurs with smaller sinks sinks and more equal mass-ratios.}
    \label{fig:mass_vs_time_inspiral}
\end{figure*}

Throughout the inspiral, mass is shed from the minidisks, travels outwards with decreasing radial velocity, comes to a halt and begins to slowly gather and fall back towards the binary (or later, remnant). This can be seen happening in~\cref{fig:inspiral_snapshots} and the amount of mass shed is quantified in the middle panel of~\cref{fig:mass_vs_time_inspiral}. This mass-shedding occurs primarily because as the orbital separation decreases, minidisk gas nearest to the edges of the minidisks is no longer contained within the binary's shrinking Roche lobes.

We verified this by again performing simulations with fixed binary separation (no inspiral), where we see that very little is shed from the minidisks. Smaller sinks and larger Mach numbers lead to more shed mass because the minidisks retain more mass later into the inspiral, when orbital shrinkage and hence shedding accelerates.

Adding alpha-viscosity to the gas causes the minidisks to viscously spread, causing a large early shedding of mass: at $ct \approx -1200\,r_{\rm g}$ the viscous runs have shed one to two orders of magnitude more than their inviscid counterparts. That excess then decays because the same viscosity which spreads the disks also drains them faster into the sinks, so that by the time shedding accelerates in the final orbits the viscous runs have comparatively little gas left to lose; the inviscid runs consequently catch up, and for $r_{\rm sink}=0.25\,R_S$ overtake shortly before merger.

Giving the minidisk gas a retrograde Keplerian rotation profile with respect to the binary orbit suppresses mass-shedding almost completely (not shown in a figure here). It also causes the minidisks to vanish earlier in the inspiral, a finding consistent with other studies~\citep{paschalidis_minidisk_2021,bright_supermassive_2024} and explained by the reduced net energy (kinetic minus gravitational) of the gas as its angular momentum around each black hole is now opposed to the binary's angular momentum. Retrograde gas configurations have been studied for MBHBs~\citep{garg_accretion-mediated_2024}. However, it is more likely that MBHB minidisks' direction of rotation matches that of the CBD from which they have been created and maintained, and that this also aligns with the individual black holes' spins due to mutual torques between the black holes and the disks~\citep{bogdanovic_alignment_2007}.

\begin{figure}
    \centering
    \includegraphics[]{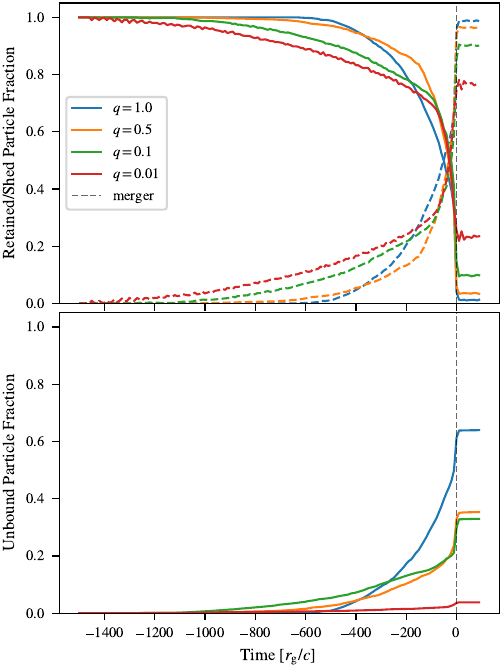}
    \caption{Time series of the fractions of retained ($r \leq 0.3 \, a(t)$), shed ($r > 0.3 \, a(t)$) and unbound ($\epsilon > 0$) particles in our ballistic particle simulations. Consistent with our hydrodynamics simulations, smaller mass-ratio binaries start shedding and unbinding particles earlier during inspiral but have shed and unbound fewer in total by merger.
    }    \label{fig:DustMassFatesTime}
\end{figure}

We find a mild, monotonic trend as mass-ratio is varied. Smaller mass-ratios start shedding mass earlier in inspiral, but have shed less in total by merger. This is true for both our hydrodynamics and particles simulations, as seen in~\cref{fig:mass_vs_time_inspiral,fig:DustMassFatesTime}.

\begin{table}
\centering
\begin{tabular}{cccccc}
\toprule
& & & & \multicolumn{2}{c}{Minidisk Gas at Merger, \%} \\
\cmidrule(lr){5-6}
$r_{\rm sink}$ [$R_{\rm S}$] & $q$ & $\alpha$ & $\mathcal{M}$ & Surviving & Unbound \\
\midrule
$0.05$ & $1.0$ & 0 & 10 & 68.7 & 10.7    \\ 
$0.05$ & \bf{0.5} & 0 & 10 & 67.0 & 12.1    \\ 
$0.05$ & \bf{0.1} & 0 & 10 & 58.0 & 6.95    \\ 
\midrule
$0.25$ & $1.0$ & 0 & 10 & 38.9 & 13.5    \\ 
$0.25$ & $1.0$ & \bf{0.1} & 10 & 8.06 & 2.58    \\ 
\midrule
$0.5$  & $1.0$ & 0 & 10 & 2.98 & 0.36    \\ 
$0.5$  & \bf{0.5} & 0 & 10 & 2.71 & 0.88    \\ 
$0.5$  & \bf{0.2} & 0 & 10 & 1.75 & 0.87    \\ 
$0.5$  & \bf{0.1} & 0 & 10 & 1.29 & 0.21    \\ 
$0.5$  & $1.0$ & \bf{0.1} & 10 & 0.47 & 0.05   \\ 
$0.5$  & $1.0$ & 0 & \bf{5} & 0.87 & $10^{-5}$   \\ 
$0.5$  & $1.0$ & 0 & \bf{15} & 25.6 & 4.8   \\ 
\midrule
$1.0$  & $1.0$ & 0 & 10 & 0.03 & $10^{-7}$ \\ 
$1.0$  & $1.0$ & 0 & \bf{15} & 0.29 & $10^{-3}$ \\ 
\bottomrule
\end{tabular}
\caption{Quantitative summary of the fate of the minidisk gas at merger ($t=0$) with respect to the start of our simulations as the black hole sink size, binary mass-ratio and gas viscosity are varied. \emph{Surviving} is the gas that has not been accreted; \emph{Unbound} is the subset of that surviving gas with positive net energy.}
\label{tab:gas_fates}
\end{table}

\subsubsection{Unbinding of minidisk gas}

Small fractions of mass are unbound during inspiral. This can be seen in the bottom panel of~\cref{fig:mass_vs_time_inspiral}, where for equal-mass binaries tiny fractions ($\sim 10^{-6} \, M_0$) of the minidisks' initial total mass are sporadically unbound and rebound. This is simply an artefact of our simulations -- atmospheric gas close to binary is unbound by the passage of the minidisks but is quickly re-bound by collision with the outer atmosphere. For unequal-mass binaries the fractions unbound throughout inspiral are larger ($\sim 10^{-3} \, M_0$) and are not artefacts -- they represent gas coming from the minidisks themselves. This gas is also re-bound, by collision with previously-shed, bound gas.

Larger quantities of gas are unbound by the merger itself, representing up to several percent of the total initial minidisk mass. When the black holes have a sink size $r_{\rm sink} \geq 1.0\,R_S$, corresponding to a black hole with dimensionless spin $\chi \approx 0.94$, essentially nothing of the minidisks survives until merger, and hence a negligible quantity is unbound by the merger so nothing interesting happens dynamically.

When the sink size is $r_{\rm sink} = 0.5\,R_S$, corresponding to a maximally-spinning black hole, as much as $25\%$ of the minidisks' total initial mass remains at merger, for our largest Mach number value of $15$. About a fifth of this gas becomes unbound by the merger. For Mach $10$, $\sim 1-3\%$ of the minidisks' total initial mass remains at merger, of which $\sim 10-50\%$ (depending on mass-ratio) is unbound by the merger -- see~\cref{tab:gas_fates}. This gas is initially launched at $\sim0.5\,c$ but, being only marginally unbound, slows to $\sim0.25\,c$ as it climbs out of the remnant's potential. It decelerates further and is largely re-bound as it sweeps up the previously-shed gas. We consider the electromagnetic emission that this would produce in~\cref{sec:expelled_luminosity}. We also performed simulations of only the final orbit before merger, such that the binary's surroundings had not been `polluted' with shed gas, and in this case the unbound outflow rapidly leaves the domain.

We also consider the cases when $r_{\rm sink} = 0.25\,R_S$ and $r_{\rm sink} = 0.05\,R_S$. In these simulations, up to $\sim 70\%$ of the minidisks' total initial mass remains at merger, of which between $\sim 1/6$ and $\sim1/3$ is unbound by the merger. This quantity is large enough compared to the amount of previously-shed gas ($\sim 4-5$ times as much), and is travelling fast enough when it reaches the previously shed gas ($\sim 0.5c$), that little of it is re-bound by collision and it instead leaves the outer boundary of the domain being still unbound. This gas could therefore continue on and run into the circumbinary disk, shocking against it. We consider the potential luminosity of these two scenarios (collision with previously-shed gas and collision with the CBD) in~\cref{sec:expelled_luminosity}.

In these cases (when $r_{\rm sink} = 0.25\,R_S$ or $r_{\rm sink} = 0.05\,R_S$), although a black hole with an ISCO at such a radius cannot exist in nature, it is still useful to consider a scenario in which significant amounts of matter are present at the merger itself. We may compare our results to binary neutron star (BNS) mergers which have ample matter is present at merger. In BNS mergers, $10^{-3}-10^{-2}\,M_\odot$ is ejected dynamically at merger by tidal torques and shock heating, with a mass-averaged velocity of $\sim0.2c$~\citep{hotokezaka_mass_2013,radice_binary_2018}. Our $r_{\rm sink} = 0.25\,R_S$ ejecta coast outward at $\simeq0.3c$, comparable to the BNS dynamical ejecta and to the fast `blue' component inferred for GW170817~\citep{villar_combined_2017}. However, unlike the gas in minidisks, neutron star matter is tightly bound by the stars' own gravity hence none of it is shed or unbound beforehand and there is no immediate target medium for unbound ejecta produced by the merger.

Black hole--neutron star mergers are a closer analogue still: whether the neutron star is disrupted outside the ISCO, and hence how much matter is ejected or forms a remnant disk, depends on the black hole spin through the ISCO radius~\citep{kawaguchi_models_2016,foucart_remnant_2018}, mirroring the strong dependence of our unbound mass on $r_{\rm sink}$. At the opposite extreme, stellar binaries overflow their Roche lobes many orbits before coalescence; most of this early mass loss remains bound and forms a circumbinary torus, while unbound ejecta are produced in the final few dynamical times before coalescence~\citep{macleod_bound_2018} and are at least partly rebound by collision with the bound torus, therefore representing a similar dynamical sequence to the one we observe in our simulations.

For our particles simulations, we again find a monotonic trend whereby smaller mass-ratios unbind particles earlier but produce fewer unbound particles by merger -- see~\cref{fig:DustMassFatesTime}. For our hydrodynamics simulations, the same early unbinding of gas occurs for smaller mass-ratios, but the amount of gas unbound at merger is not monotonic: our intermediate mass-ratios ($q=0.5,0.2$) produce the most, followed by equal-mass ($q=1.0$) and finally most unequal-mass ($q=0.1$) -- see~\cref{tab:gas_fates}.

The first of these findings (that smaller mass-ratio binaries unbind gas earlier) is not surprising given that there is a larger quantity of marginally-bound gas at the start of the simulation for more unequal-mass binaries. The second finding (that the merger of small mass-ratio binaries produces less unbound gas) is less obvious. It seems there is a trade-off between having more marginally-bound gas (true for smaller mass-ratios) and having more gas present near merger, where greater unbinding occurs (true for larger mass-ratios).

\section{Electromagnetic Emission}
\label{sec:luminous_signatures}

Here we present luminosity estimates from three processes involving the minidisk gas that occur in our simulations: accretion during inspiral, ejection by the merger and subsequent collision with previously-shed gas, and accretion of a fallback disk that forms from a combination of shed and ejected gas.

All luminosity estimates are made based on results from our simulations in which the black holes could exist in nature (that is, with an ISCO radius greater than half their Schwarzschild radius, or, equivalently, with spin below that of a maximally spinning Kerr black hole). We quote each characteristic timescale and luminosity for two fiducial systems: a $M_{\rm bin} = 10^7\,M_\odot$ mass binary in the upper range of the LISA band, and a $M_{\rm bin} = 30\,M_\odot$ mass binary typical of those detected by LVK. The gravitational time-unit differs between them by a factor of $\sim 1 / 30000$, so every predicted timescale compresses correspondingly for the stellar-mass case. Our estimate of the minidisks' masses at decoupling from~\cref{sec:minidisk_masses} sets the scale of the emission. There, we took the minidisks to accrete at the Eddington rate at decoupling, with a radiative efficiency $\eta_{\rm r} = 0.1$.

Our most luminous transient predictions come from our simulation with parameters $r_{\rm sink}=0.5\,R_S$, $q=1$ and Mach number $\mathcal{M}=15$. This is an equal-mass binary of two extremal Kerr black holes, where the spiral waves in the disks are weak enough that a significant amount of the initial minidisk mass survives until merger. For larger sink sizes (slower-spinning black holes), the minidisks do not survive until merger. However, they can survive until a few orbits before merger, at which point they undergo rapid accretion of the remaining gas, which may be bright.

\subsection{Of the accreted gas}
\label{sec:accreted_luminosity}

For most of our simulated inspiral -- the first $\sim\!14$~hours for $M_{\rm bin} = 10^7\,M_\odot$, or $\sim\!0.15$~s for $30\,M_\odot$ -- the minidisks accrete at a roughly constant rate, $\dot{M}_{\rm steady}$. This leads to an accretion luminosity $L_{\rm steady} \approx 0.2-1.5\,L_{\rm Edd}$, greatest for hotter disks and for more slowly spinning black holes, whose larger sinks drain them faster. Unlike in the case of an unequal-mass binary being fed by circumbinary accretion streams, where the secondary accretes gas preferentially, the two disks in our simulations drain at a similar fractional rate, $\dot{M}_i/M_i$, for all mass-ratios.

The bottom panel of~\cref{fig:mass_vs_time_inspiral_analytic_fits} shows the total $\dot{M}_{\rm steady}(t)$ for our four mass ratios. For near-equal-mass binaries ($q=1.0,\,0.5$), the accretion rate rises sharply as the binary approaches merger. The onset of this ramp-up occurs hours before merger in the supermassive binary case, and milliseconds in the stellar-mass case. It is far stronger in higher-Mach disks. At $\mathcal{M}=10$ the accretion rate reaches $\sim\!10\,\dot{M}_{\rm steady}$ just before merger, whilst for $\mathcal{M}=15$ it reaches $\sim\!10^2\,\dot{M}_{\rm steady}$. This is because the weaker spiral wave driven accretion earlier in inspiral lowers the steady rate and leaves far more gas for the final orbits. This pre-merger accretion spike leads to luminosities of $\approx2-30 \, L_{\rm Edd}$.

A similar, albeit more modest, rise in both the accretion rate and luminosity at merger has been predicted by others~\citep{avara_accretion_2024,ennoggi_relativistic_2025} for merging supermassive binaries. This behaviour is also reminiscent of the scenario considered in ~\citet{perna_short_2016} where a merging stellar-mass binary is accompanied by a cold, magnetically-inactive fossil disk that is viscously frozen until the approaching companion tidally re-heats it in the final orbits before merger. In that case, the heating re-ionises the disk and the magneto-rotational instability drives rapid pre-merger accretion that could produce a gamma-ray burst.

Where the minidisks are drained before merger, the accretion luminosity instead fades. This is the case when the disks are hotter ($\mathcal{M}=5$), and when the black holes are more slowly spinning ($r_{\rm sink}=1.0\,R_S$) or are more unequal in mass. At $q=0.2$ the rate rises later, and only to $\sim 2\,\dot{M}_{\rm steady}$; at $q=0.1$ it instead \textit{decreases} through the final orbits, to $\sim0.2\,\dot{M}_{\rm steady}$ at merger. This tracks the gas remaining just before merger, which falls steeply with mass ratio. The primary's disk empties first, while the gas left in the secondary's disk is mostly stripped and shed rather than accreted.  For the most unequal-mass systems there is therefore little gas left to be consumed at merger, and the inspiral luminosity dims rather than brightens.

This suggests that, for a mass ratio measured independently from the gravitational wave signal, the pre-merger accretion behaviour constrains the minidisks' properties: near-equal-mass binaries brighten into the merger only if their disks are cold and the black holes near-maximally spinning, while hotter disks, more slowly spinning holes and unequal-mass binaries ($q \lesssim 0.1$) dim instead. For the LVK band the pre-merger spike reaches $10^{40}-10^{41}$~erg \,s$^{-1}$ and lasts only milliseconds, whilst in the LISA band the same spike lasts hours and reaches $10^{45}-10^{46}$~erg \,s$^{-1}$.

An equal-mass binary whose minidisks drain before merger dims in the same way, however, so a dimming alone does not identify an unequal-mass system. We caveat these results with the reminder that our varying-mass-ratio runs used a sink radius equivalent to the ISCO of an extremal Kerr black hole, and that general-relativistic effects are relevant for the matter dynamics so close to merger, which our simulations do not currently include. Also, a multi-wavelength analysis of the lightcurves coming from the disks, such as that of~\cite{krauth_disappearing_2023}, would be needed to make predictions of their emission spectrum.

\subsection{Of the ejected gas}
\label{sec:expelled_luminosity}

We now consider mildly-relativistic ejecta unbound at merger. We denote the total unbound mass as $M_{\rm ej} = f_{\rm ej}\,M_{\rm dec}$, where $f_{\rm ej}$ is its fraction of the combined minidisk masses at decoupling. Where gas is unbound, our simulations give $f_{\rm ej}\sim10^{-4}-10^{-3}$. The ejecta therefore carries kinetic energy
\begin{align}
    E_{\rm ej} &= \frac{1}{2}M_{\rm ej}v_{\rm ej}^{2}
    \\ &\approx 10^{35}
      \left(\frac{\beta}{0.3}\right)^{\!2}
      \!\left(\frac{0.1}{\eta_{\rm r}}\right)
      \left(\frac{f_{\rm ej}}{10^{-2}}\right)
      \!\left(\frac{M_{\rm bin}}{M_\odot}\right)^{\!2}\ \mathrm{erg},\notag
    \label{eq:E_ej}
\end{align}
where $v_{\rm ej}=\beta c$ is the ejecta velocity and $\eta_{\rm r}$ is the radiative efficiency of accretion -- see~\cref{eq:M_MD}. For $M_{\rm bin}=10^7\,M_\odot$ and $\beta\sim0.3$, this gives $E_{\rm ej}\sim10^{47} - 10^{48}$~erg. For a stellar-mass $30\,M_\odot$ binary the same expression gives $E_{\rm ej}\sim 10^{36} - 10^{37}$~erg, eleven orders of magnitude smaller in absolute terms -- but delivered on a proportionally shorter timescale, so that the peak luminosity as a fraction of Eddington remains identical across the two regimes.

Ejecta escaping the binary will encounter two successive obstacles: the annulus of gas shed during the inspiral, which has collected at $r_{\rm FB}\sim\mathcal{O}(10\,r_{\rm g})$, and the inner rim of the circumbinary disk left at $r_{\rm CBD}\approx2-3\,a_{\rm dec}\sim70-100\,r_{\rm g}$. In our simulations, we observe the ejecta colliding with the annulus of shed gas, but cannot observe it colliding with the circumbinary disk as we do not include it. Even so, we make estimates here of the electromagnetic emission that would result from each collision.

The ejecta reach the shed-gas annulus on a timescale
\begin{equation}
    t_{\rm shed} = \frac{r_{\rm FB}}{v_{\rm ej}}
    \approx 5\times10^{-5}
      \left(\frac{r_{\rm FB}}{10\,r_{\rm g}}\right)
      \left(\frac{0.3}{\beta}\right)
      \frac{M_{\rm bin}}{10^7\,M_\odot}\ \mathrm{yr},
    \label{eq:t_shed}
\end{equation}
which for $M_{\rm bin}=10^7\,M_\odot$ is minutes to an hour, and for $M_{\rm bin}=30\,M_\odot$ is only $\sim\!5\,$ms.  If the ejecta were arrested here (as is largely the case in our $r_{\rm sink}=0.5\,R_S$ simulations), the kinetic energy thermalises at $r_{\rm FB}$ with a characteristic luminosity
\begin{align}
    &L_{\rm shed} = \frac{E_{\rm ej}}{t_{\rm shed}}
     \\ &\approx 7\times10^{36}
      \left(\frac{\beta}{0.3}\right)^{\!3}
      \!\left(\frac{0.1}{\eta_{\rm r}}\right)
      \left(\frac{f_{\rm ej}}{10^{-4}}\right)
      \left(\frac{10\,r_{\rm g}}{r_{\rm FB}}\right)
      \frac{M_{\rm bin}}{M_\odot}\ \mathrm{erg\,s}^{-1}, \notag
    \label{eq:L_shed}
\end{align}
giving $L_{\rm shed}\sim10^{43}-10^{44}$~erg~s$^{-1}$ for $M_{\rm bin}=10^7\,M_\odot$, and $L_{\rm shed}\sim 10^{38}-10^{39}$~erg~s$^{-1}$ for $M_{\rm bin}=30\,M_\odot$.  In either case the Eddington-fraction expression is
identical,
\begin{equation}
    \frac{L_{\rm shed}}{L_{\rm Edd}}
    \approx 0.05
      \left(\frac{\beta}{0.3}\right)^{\!3}
      \!\left(\frac{0.1}{\eta_{\rm r}}\right)
      \left(\frac{f_{\rm ej}}{10^{-4}}\right)
      \left(\frac{10\,r_{\rm g}}{r_{\rm FB}}\right),
    \label{eq:L_shed_Edd}
\end{equation}
so the brightness of the shock reaches $\sim0.03-0.3 \,L_{\rm Edd}$. For a supermassive binary the flash lasts less than an hour; for a stellar-mass binary it lasts only a few milliseconds.

If the ejecta are not arrested because the amount of shed gas is insufficient to halt it (as in the $r_{\rm sink} \leq 0.25\,R_S$ cases), it would propagate on to the CBD inner rim (at least in the MBHB case). Moreover, in three dimensions the ejecta need not be strictly coplanar: gas launched with even a modest inclination can clear the shed-gas annulus and reach the CBD. In this case the characteristic travel time is
\begin{equation}
    t_{\rm CBD} = \frac{r_{\rm CBD}}{v_{\rm ej}}
    \approx 4\times10^{-4}
      \left(\frac{r_{\rm CBD}}{70\,r_{\rm g}}\right)
      \left(\frac{0.3}{\beta}\right)
      \frac{M_{\rm bin}}{10^7\,M_\odot}\ \mathrm{yr},
    \label{eq:t_CBD}
\end{equation}
which is several hours for $M_{\rm bin}=10^7\,M_\odot$, with peak luminosity
\begin{align}
    &L_{\rm CBD} = \frac{E_{\rm ej}}{t_{\rm CBD}}
    \\ &\approx 10^{36}
      \left(\frac{\beta}{0.3}\right)^{\!3}
      \!\left(\frac{0.1}{\eta_{\rm r}}\right)
      \left(\frac{f_{\rm ej}}{10^{-4}}\right)
      \left(\frac{70\,r_{\rm g}}{r_{\rm CBD}}\right)
      \frac{M_{\rm bin}}{M_\odot}\ \mathrm{erg\,s}^{-1}, \notag
    \label{eq:L_CBD}
\end{align}
or
\begin{equation}
    \frac{L_{\rm CBD}}{L_{\rm Edd}}
    \approx 10^{-2}
      \left(\frac{\beta}{0.3}\right)^{\!3}
      \!\left(\frac{0.1}{\eta_{\rm r}}\right)
      \left(\frac{f_{\rm ej}}{10^{-4}}\right)
      \left(\frac{70\,r_{\rm g}}{r_{\rm CBD}}\right).
    \label{eq:L_CBD_Edd}
\end{equation}
The CBD shock is an order of magnitude fainter than the shed-gas shock because the same energy is now emitted over a longer timescale. It lasts for hours rather than minutes and reaches $\sim 1-5\%\,L_{\rm Edd}$.

\subsection{Of the fallback disk}
\label{sec:fallback_luminosity}

\begin{figure}
    \centering
    \includegraphics[]{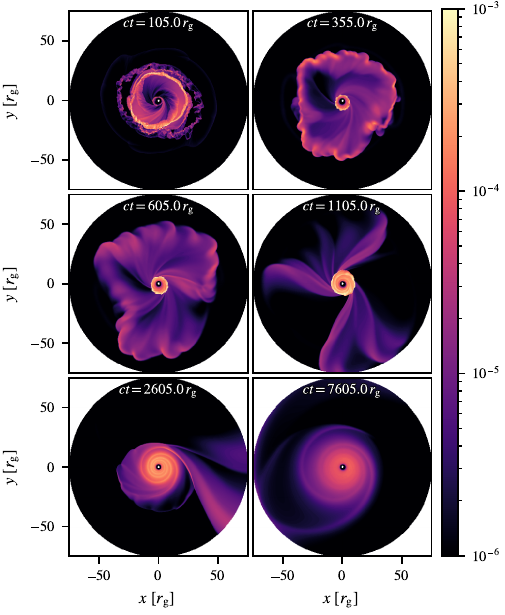}
    \caption{Snapshots of the gas' surface density post-merger. The gas begins in a fairly narrow annulus but eventually forms a `smoother' disk that accretes onto the remnant on a viscous-like timescale. $\alpha=0.1$ in this simulation.  }    \label{fig:fallback_mass_snapshots}
\end{figure}

Our simulations show that, post-merger, the shed gas forms an annulus around $r_{\rm FB} \sim 10-20 \,r_{\rm g}$. This gas circularizes, combines with any minidisk gas that made it to merger, and forms a fallback disk around the remnant that accretes promptly onto it -- see~\cref{fig:fallback_mass_snapshots}.  Simulations where the minidisks survive closer to merger (higher spins, Mach numbers and mass-ratios) shed more gas and shed gas later into the inspiral, forming a more massive fallback disk that is closer to the remnant and hence accretes promptly.

The total radiative energy available from the fallback disk is
\begin{equation}
    E_{\rm FB} = \eta_{\rm r}\,M_{\rm FB}\,c^2,
    \label{eq:E_FB}
\end{equation}
where $M_{\rm FB} = f_{\rm fb}\,M_{\rm dec}$ is the total fallback mass, with $f_{\rm fb}$ the fraction of the combined minidisk mass at decoupling that goes on to form the fallback disk ($f_{\rm fb} \sim 10^{-5}-10^{-2}$).  Substituting~\cref{eq:M_MD} once again,
\begin{equation}
    E_{\rm FB} \approx 3\times 10^{35}
      \left(\frac{f_{\rm fb}}{10^{-2}}\right)
      \left(\frac{M_{\rm bin}}{M_\odot}\right)^{\!2}\ \mathrm{erg},
    \label{eq:E_FB_num}
\end{equation}
independent of $\eta_{\rm r}$.  For $M_{\rm bin}=10^7\,M_\odot$ this gives $E_{\rm FB}\sim 10^{46}-10^{49}$~erg, and for $M_{\rm bin}=30\,M_\odot$ it gives $E_{\rm FB}\sim 10^{35}-10^{38}$~erg.

\Cref{eq:visc_time} gives the viscous accretion time for the fallback disk as
\begin{equation}
    t_{\rm FB} \equiv t_{\rm visc}(r_{\rm FB})
    = \frac{2}{3}\frac{r_{\rm FB}^{3/2}}{\alpha h^2 M_{\rm rem}^{1/2}}
    \approx 2\times 10^4
      \!\left(\frac{r_{\rm FB}}{10\,r_{\rm g}}\right)^{\!3/2}\!r_{\rm g}/c
    \label{eq:t_fb}
\end{equation}
where $M_{\rm rem}$ is the remnant black hole's mass. We can also estimate the viscous accretion time directly from simulations by studying the decay in the amount of mass remaining in the domain post-merger as it is accreted onto the remnant. Using~\cref{eq:t_fb} and the value of $\alpha=0.1$ that we employ in these post-merger simulations, the predicted fallback times for sink radii $r_{\rm sink}=0.05 \, R_S$, $0.5 \, R_S$ and $1.0 \, R_S$ are $ct_{\rm FB} \equiv ct_{\rm visc}(r_{\rm FB}) \approx 5\times 10^4 \,r_{\rm g}$, $ 2\times 10^4\,r_{\rm g}$ and $7 \times10^3\,r_{\rm g}$, respectively, matching fairly well the mass $e$-folding values we extract from our simulations ($ct_e \approx 6 \times 10^4\,r_{\rm g}, 3 \times 10^4\,r_{\rm g}, 1 \times 10^4\,r_{\rm g}$).

Converting these times to physical units via $t\,[\mathrm{yr}] = t\,[M]\times GM_{\rm bin}/(c^3\,\mathrm{yr})$ gives
\begin{equation}
    t_{\rm FB} \approx 3\times 10^{-2}
      \left(\frac{r_{\rm FB}}{10\,r_{\rm g}}\right)^{\!3/2}
      \frac{M_{\rm bin}}{10^7 M_\odot}\ \mathrm{yr},
    \label{eq:t_fb_yr}
\end{equation}
meaning the fallback timescale of the gas expelled from the minidisks during inspiral covers a large range: on the order of days to a few months for $M_{\rm bin}\sim 10^7\,M_\odot$, and only a few seconds to tens of seconds for $M_{\rm bin}\sim 30\,M_\odot$. This fallback timescale is considerably shorter than the time taken for the circumbinary disk to migrate inwards onto the remnant from where it was left behind at decoupling, which is on the order of months to years for LISA sources.

The characteristic luminosity is
\begin{equation}
    L_{\rm FB} = \frac{E_{\rm FB}}{t_{\rm FB}}
    \approx 2\times 10^{36}
      \left(\frac{f_{\rm fb}}{10^{-2}}\right)
      \left(\frac{r_{\rm FB}}{10\,r_{\rm g}}\right)^{\!-3/2}
      \frac{M_{\rm bin}}{M_\odot}\ \mathrm{erg\,s}^{-1},
    \label{eq:L_FB}
\end{equation}
giving $L_{\rm FB}\sim 10^{40}- 10^{43}$~erg~s$^{-1}$ for $M_{\rm bin}=10^7\,M_\odot$, and $L_{\rm FB}\sim 10^{34}-10^{37}$~erg~s$^{-1}$ for $M_{\rm bin}=30\,M_\odot$. As a fraction of the Eddington luminosity of the remnant,
\begin{equation}
    \frac{L_{\rm FB}}{L_{\rm Edd}}
    \approx 2\times 10^{-2}
      \left(\frac{f_{\rm fb}}{10^{-2}}\right)
      \left(\frac{r_{\rm FB}}{10\,r_{\rm g}}\right)^{\!-3/2},
    \label{eq:L_FB_Edd}
\end{equation}
which remains independent of $M_{\rm bin}$ and $\eta_{\rm r}$. Smaller sink sizes (corresponding to higher black hole spins) are most luminous because they have higher values of $f_{\rm fb}$, and smaller values of $r_{\rm FB}$ because the minidisks persist longer and shed gas later into the inspiral, at smaller radii.

The fallback luminosity is the faintest of the three emission channels, at $\lesssim0.2\%\,L_{\rm Edd}$ in most of our runs and $\sim\!1\%\,L_{\rm Edd}$ at most. For $M_{\rm bin}=10^7\,M_\odot$ the fallback timescale is $t_{\rm FB}\sim 12-27$~days and for $M_{\rm bin}=30\,M_\odot$ it is $t_{\rm FB}\sim 3-8$ seconds, so the emission, whilst faint, is relatively prompt following the merger and essentially coincident with the GW ringdown.
\begin{table}
  \centering
  \small
  \setlength{\tabcolsep}{3pt}
  \begin{tabular}{llccl}
    \hline
    Mechanism & $M_{\rm bin}$ $[M_{\odot}]$ & $L$ [erg\,s$^{-1}$] & $L/L_{\rm Edd}$ & Duration \\
    \hline
    Steady     & $10^7$ & $10^{44}-10^{45}$                       & $10^{-1}-1$              & hours \\
    accretion  & $30$   & $10^{39}-10^{40}$               &                          & $<1$\,s \\
    \hline
    Pre-merger & $10^7$ & $10^{45}-10^{47}$    & $1-10^2$      & hours \\
    spike      & $30$   & $10^{40}-10^{41}$ &                      & milliseconds \\
    \hline
    Shed-gas   & $10^7$ & $10^{44}$                   & $10^{-1}$      & mins -- hour \\
    shock      & $30$   & $10^{38}-10^{39}$ &                      & milliseconds \\
    \hline
    CBD shock  & $10^7$ & $10^{43}-10^{44}$           & $10^{-2}-10^{-1}$ & hours \\
    \hline
    Fallback   & $10^7$ & $10^{40}-10^{43}$     & $10^{-5}-10^{-2}$  & weeks \\
    disk       & $30$   & $10^{34}-10^{37}$     &                          & seconds \\
    \hline
  \end{tabular}
  \caption{Summary of the predicted luminous emission, for binary masses $M_{\rm bin} = 10^7$ and $30\,M_\odot$, with $q=1$, $\eta_{\rm r}=0.1$ and $\beta = 0.3$.  Each range spans our runs with $r_{\rm sink} = 0.5$ and $1.0\,R_S$ and $\mathcal{M}=5$--$15$: the bright end is set by $r_{\rm sink} = 0.5\,R_S$ and $\mathcal{M}=15$, the faint end by $r_{\rm sink} = 1.0\,R_S$ and $\mathcal{M}=10$.}
  \label{tab:lum_summary}
\end{table}

\section{Conclusions}
\label{sec:conclusions}

\subsection{Spiral-wave-driven draining of minidisks}

We have studied the dynamics of minidisks surrounding a merging black-hole
binary and characterised the electromagnetic emission they are expected to
produce. Even in the absence of an explicit viscosity, the minidisks drain at
a rate that is well described by an effective viscosity associated with the
shocks formed by tidally driven spiral density waves, an effect previously
investigated for fixed-separation binaries by~\cite{ryan_minidisks_2017,huang_disk_2025}.
By first studying fixed-separation binaries, we find empirically that this
effective viscosity depends exponentially on the ratio of the sink radius to
the binary separation, and that it scales as
$\alpha_{\rm spiral} \propto \mathcal{M}^{-2}$, so that colder disks accrete
more slowly. These relationships, which have not been established before,
hold throughout the inspiral and yield a closed-form expression for the
evolution of the minidisk masses and accretion rates. Its predictions agree
well with a suite of simulations in which we vary both the binary parameters
and the gas properties. In particular, they suggest that accretion of the
minidisk gas may accelerate rapidly during the final few orbits before
merger, but only for close-to-equal-mass binaries.

Consistent with previous work~\citep{paschalidis_minidisk_2021,bright_supermassive_2024},
we find that minidisk survival depends critically on the ISCO, and hence on
black hole spin: since the sink radius is set by the ISCO, a small but
non-negligible reservoir of gas persists to coalescence only for rapidly
spinning accretors. Where survival is possible, the mass reaching merger is
further governed by the thermodynamic state of the gas, through the Mach
number dependence of the spiral-wave transport.

This conclusion differs from that of \citet{huang_disk_2025}, who argued that
spiral shocks are effective at draining a relic disk. We point out here that
a fossil disk that is magnetically inactive should also be cold; at radii
$r \lesssim 10^4\,r_g$, a Mach number $\mathcal{M} \simeq 5$ requires
$T \gtrsim 10^7$\,K, far above the $\sim 10^3$\,K threshold for thermal
ionisation of alkali metals, so a
disk with this aspect ratio could not be magnetically dead. A genuinely dead
disk instead has $\mathcal{M} \sim 10^{3}$--$10^{4}$ at these radii, where
the efficacy of the spiral waves may be reduced by many orders of magnitude
(\cref{sec:fixed-sep}). The draining times obtained at $\mathcal{M} \simeq 5$
should therefore be regarded as a lower limit on the lifetime of a cold
relic disk.

\subsection{Mass loss and electromagnetic counterparts}

Gas is also shed across the outer Lagrange points during inspiral. This
represents up to a percent of the CBD-decoupling mass, and settles into a
fallback annulus (and later, disk) post-merger. A yet smaller, sub-percent
fraction is unbound at merger and travels outward at a mildly relativistic
speed ($\beta\sim0.2$--$0.3$) until it collides with the previously shed gas.
These fractions depend strongly on sink size, and hence on black-hole spin,
but only weakly and non-monotonically on mass ratio. Similar trends have been
seen in the disk and ejecta masses of simulated BHNS mergers, for example
by~\cite{kawaguchi_models_2016,foucart_remnant_2018,matur_impact_2025,topolski_black_2026}.

Together, these channels imply a multi-component electromagnetic counterpart
to late-stage BBH inspiral with a clear hierarchy of timescales. For a system
with $M_{\rm bin} = 10^7\,M_\odot$ there is first an accretion spike in the
final $\sim\!2$ hours, reaching $\sim\!10$--$100$ times the steady rate for
$q\gtrsim0.5$; then a prompt ejecta flash of order $0.1\,L_{\rm Edd}$ lasting
$\sim\!30$ minutes as the ejecta shocks the shed-gas annulus, or a dimmer,
hours-long emission should it instead reach the circumbinary rim at
$r_{\rm CBD}\sim 70\,r_{\rm g}$; then a fallback afterglow at a few per cent
of $L_{\rm Edd}$ lasting weeks; and finally the much slower, months-to-years
re-brightening as the circumbinary disk viscously recovers. For stellar-mass
binaries the whole sequence compresses by the ratio of gravitational
timescales into a sub-second precursor, a millisecond flash and a
seconds-long afterglow. The tentative EM associations with
GW150914~\citep{connaughton_fermi_2016} and GW190521~\citep{graham_candidate_2020}
illustrate that such transients are already being searched for. However,
unlike BNS and BHNS mergers, in which the neutron star guarantees that matter
is present at merger, binary black holes entering late inspiral with
minidisks may not retain their gas until merger, consistent with the current
absence of confirmed electromagnetic counterparts to LIGO--Virgo--KAGRA
gravitational-wave detections.

\subsection{Outlook}

Several extensions would be required to sharpen these predictions into
quantitative ones for observational follow-up. Three-dimensional simulations
are needed to track the inclination distribution of merger-ejected gas, which
determines whether the ejecta is arrested by the shed-gas annulus or
propagates onward to shock the circumbinary disk. Magnetohydrodynamic and
ionisation-state treatments are required to resolve the dead-disk question
for stellar-mass binaries, where whether the gas is viscously active sets the
level of pre-merger luminosity. Relativistic hydrodynamics, and ultimately
full numerical-relativity coupling, would be necessary to capture the
dynamics of the final orbits and to link any electromagnetic emission to the
gravitational waves produced by the merging black holes.

Finally, we remain curious about why the efficacy of the spiral density waves
depends so strongly on the radius at which the inner edge of the disk is
truncated by our sink. A radial dependence of the strength of spiral-wave
shocks has been found before~\citep{savonije_tidally_1994,blondin_tidally-driven_2000}
and attributed to the tighter winding of the spirals at smaller
radii~\citep{ju_global_2016}. However, to our knowledge no systematic
investigation of how the size of the accretor affects the accretion rate has
been performed, and this will be the focus of a follow-up study.

\section*{Acknowledgements}

M.J.H. acknowledges support from the National Science Foundation under Grant Number AST-2408034. J.Z. acknowledges support from the LISA Preparatory Science Program under NASA award 80-NSSC-24K0440.

The authors are grateful for the use of the Palmetto 2 High Performance Computing Facility based at Clemson University.

\section*{Data Availability Statement}

The data used to perform the analyses and produce the figures in this article were obtained using the Sailfish (\href{Sailfishv0.8}{https://www.github.com/CAL/Sailfishv0.8}) codebase, originally developed by J. Zrake, and will be shared with any interested party upon reasonable request.

\appendix

\section{Analytic expression for minidisks' mass decay during inspiral}
\label{app:decay_law}

We observe an exponential decay in time of the minidisks' mass in our fixed-separation binary simulations such that $M_{\rm disk}(t) = M_{\rm disk}(t=0) \,e^{-k_{\rm drain} t}$. In the inspiral case, the rate of mass accretion is not purely exponential, but rather accelerates as merger approaches. This is because the binary separation, $a(t)$, decreases in time, hence the decay coefficient, $k_{\rm drain}(t)$, increases. The binary orbital period, $P_{\rm bin}(t)$, is also now a function of time. Here, we integrate the fixed-separation draining law over the duration of the inspiral in order to obtain an analytic expression for the evolution of the minidisks' masses in the inspiral case.

Dropping the \textit{drain} subscript of $k_{\rm drain}$, and the \textit{disk} subscript of $M_{\rm disk}$, this leads to the equations
\begin{equation}
    \frac{\mathrm{d}M}{\mathrm{d}t} = -k(t)\,M(t),
    \qquad
    k(t)\,P_{\rm bin}(t) = C\,\mathcal{M}^{-2}\,\alpha_{\rm eff}(t),
\end{equation}
where
\begin{equation}
    \alpha_{\rm eff} = \alpha_{\rm spiral}(t) + \alpha,
    \, \, \, \, \,
    \alpha_{\rm spiral}(t) = A\,\mathrm{e}^{B x(t)},
    \, \, \, \, \,
    x(t) \equiv \frac{r_{\rm sink}/R_S}{a(t)/r_{\rm g}},
    \label{eq:alpha_eff_law}
\end{equation}
and $A$, $B$ and $C$ are fitted constants. Integrating to find the mass at a given time, $t$, gives
\begin{equation}
    M(t) = M_0 \exp\!\left[-\mathcal{I}(t)\right],
    \qquad
    \mathcal{I}(t) = \int_{t_0}^{t} k(t')\,\mathrm{d}t' .
    \label{eq:decay_ode}
\end{equation}
Using $P_{\rm bin}(t) = 2\pi a(t)^{3/2}$ (in units $G=c=M_{\rm bin}=1$), the drain rate per unit time is
\begin{equation}
    k(t) = \frac{C}{\mathcal{M}^{2}}\,\frac{A\,\mathrm{e}^{Bx} + \alpha}{2\pi a^{3/2}}.
    \label{eq:rate_per_time}
\end{equation}
The binary separation itself shrinks according to \citet{peters_gravitational_1964},
\begin{equation}
    a^4 = \kappa\,\tau,
    \qquad
    \tau \equiv -t,
    \qquad
    \kappa = \frac{256}{5}\,\frac{q}{(1+q)^2},
    \label{eq:peters}
\end{equation}
with $\tau$ the time remaining until merger and $q$ the binary mass ratio;
$\kappa = 64/5$ for $q=1$.

It is now possible to write the integral in~\cref{eq:decay_ode} entirely in terms of $x$. In these units $r_{\rm g} = 1$, so $x = \hat{r}_{\rm sink}/a$, where $\hat{r}_{\rm sink} \equiv r_{\rm sink}/R_S$. From $a = \hat{r}_{\rm sink}/x$ and \cref{eq:peters},
\begin{equation}
    \tau = \frac{\hat{r}_{\rm sink}^4}{\kappa\,x^4},
    \qquad
    \mathrm{d}t = -\mathrm{d}\tau = \frac{4\,\hat{r}_{\rm sink}^4}{\kappa\,x^5}\,\mathrm{d}x .
    \label{eq:jacobian}
\end{equation}
Substituting \cref{eq:rate_per_time,eq:jacobian} into \cref{eq:decay_ode}, and using $a^{-3/2} = x^{3/2} \hat{r}_{\rm sink}^{-3/2}$,
\begin{equation}
    \mathcal{I}
    = \frac{2C\,\hat{r}_{\rm sink}^{5/2}}{\pi\kappa\,\mathcal{M}^{2}}
      \int_{x_0}^{x} x'^{\,-7/2}\left(A\,\mathrm{e}^{B x'} + \alpha\right)\mathrm{d}x' .
    \label{eq:I_integral}
\end{equation}
The $\alpha$-viscosity term integrates directly, $\int x^{-7/2}\,\mathrm{d}x = -\tfrac{2}{5}x^{-5/2}$. For the spiral-wave term, repeated integration by parts is required:
\begin{align}
    \int x^{-7/2}\mathrm{e}^{Bx}\mathrm{d}x
      &= -\tfrac{2}{5}x^{-5/2}\mathrm{e}^{Bx}
         + \tfrac{2B}{5}\!\int x^{-5/2}\mathrm{e}^{Bx}\mathrm{d}x, \\
    \int x^{-5/2}\mathrm{e}^{Bx}\mathrm{d}x
      &= -\tfrac{2}{3}x^{-3/2}\mathrm{e}^{Bx}
         + \tfrac{2B}{3}\!\int x^{-3/2}\mathrm{e}^{Bx}\mathrm{d}x, \\
    \int x^{-3/2}\mathrm{e}^{Bx}\mathrm{d}x
      &= -2x^{-1/2}\mathrm{e}^{Bx}
         + 2B\!\int x^{-1/2}\mathrm{e}^{Bx}\mathrm{d}x.
\end{align}
Substituting $s = \sqrt{Bx}$ and using $\int_0^z \mathrm{e}^{s^2}\mathrm{d}s = (\sqrt{\pi}/2)\,\mathrm{erfi}(z)$, where $\mathrm{erfi}(z) = -\mathrm{i}\,\mathrm{erf}(\mathrm{i}z)$ is the imaginary
error function,
\begin{equation}
    \int x^{-1/2}\mathrm{e}^{Bx}\,\mathrm{d}x
    = \sqrt{\frac{\pi}{B}}\;\mathrm{erfi}\!\left(\sqrt{Bx}\right).
\end{equation}
Collecting terms and denoting $I(x) = \int x^{-7/2}\mathrm{e}^{Bx}\,\mathrm{d}x$, we find
\begin{equation}
    \begin{aligned}
    I(x) = &-\mathrm{e}^{Bx}\left[
        \frac{2}{5}x^{-5/2}
      + \frac{4B}{15}x^{-3/2}
      + \frac{8B^2}{15}x^{-1/2}\right] \\
      &+ \frac{8B^2}{15}\sqrt{\pi B}\;
        \mathrm{erfi}\!\left(\sqrt{Bx}\right).
    \end{aligned}
    \label{eq:J_closed}
\end{equation}
The expression for the mass at a given time then follows as
\begin{equation}
    \begin{aligned}
    \frac{M(t)}{M_0}
    = &\exp\!\left\{-\frac{2AC\,\hat{r}_{\rm sink}^{5/2}}{\pi\kappa\,\mathcal{M}^{2}}
      \Big[I\big(x(t)\big) - I\big(x(t_0)\big)\Big]\right\} \\
      &\times
      \exp\!\left\{-\frac{4C\alpha}{5\pi\kappa\,\mathcal{M}^{2}}
      \Big[a(t_0)^{5/2} - a(t)^{5/2}\Big]\right\},
    \end{aligned}
    \label{eq:M_closed}
\end{equation}
where we have used $\hat{r}_{\rm sink}/x = a$ in the second factor. The spiral-wave and viscous contributions separate, and the viscous factor is independent of the sink size, as expected for draining set by the disk's own viscosity rather than by the sink. At fixed separation the second term reduces to $\exp(-C\mathcal{M}^{-2}\alpha\,t/P_{\rm bin})$.
All terms may be evaluated directly, with the exception of $\mathrm{erfi}$ whose numerical values are readily available in standard numerical libraries. This is the expression plotted in~\cref{fig:mass_vs_time_inspiral_analytic_fits} which matches our simulation results very well. We have verified \cref{eq:M_closed} against direct numerical integration of \cref{eq:decay_ode} and find agreement to
better than one part in $10^{9}$.



\bibliographystyle{mnras}
\bibliography{references} 

\appendix

\bsp	
\label{lastpage}
\end{document}